\documentclass[sigconf,nonacm]{acmart}
\begin{document}
\title{When Successful Reads Fall Behind: Evaluating Budgeted Feed Ingestion}
\author{Jinyu Lu}
\affiliation{%
  \institution{Beijing Electronic Science and Technology Institute}
  \city{Beijing}
  \country{China}
}
\email{sdjzuljy2021@163.com}

\begin{abstract}
A feed reader can complete every scheduled read and still accumulate a backlog. We study how to evaluate ingestion under a shared request budget when sources reject reads, limit page size, or expire records. We separate attempted requests, successful reads, and records delivered by a deadline. We reproduce 150 paired simulations, evaluate four policies and four ablations on additional synthetic traces, and run 3,000 SQLite replays with explicit cursors and retention windows. On burst traces with one rate-limited feed, an equal schedule with a waiting rule retrieves 98.90\% of relevant records both with unrestricted reads and with eight rows per read. Yet the fraction delivered within 60 seconds falls from 99.83\% to 53.68\%. At four rows per read, shortening retention to 60 seconds improves the adaptive policy's on-time fraction by 37.19 percentage points while reducing coverage by 18.84 points. Expiration frees capacity for recent arrivals but discards older records. These results show why an ingestion benchmark should account for outstanding and expired records alongside successful reads and delay percentiles.
\end{abstract}

\maketitle

\noindent\textbf{Code and data.} The replay scripts and synthetic data are available at
\url{https://github.com/Mrlujinyu/feed-ingestion-replay}.

\section{Introduction}
A data ingestion job reads six feeds every 45 seconds. Operations staff see a healthy request rate. A downstream application, however, needs an answer to a different question: how many of the records that arrived in the last minute are available for processing? Two mechanisms separate these observations. A source can reject a scheduled read. Even when it accepts the read, it may return only the oldest page of a growing queue.

Consider an audit service that monitors an organization's own publications for accidental disclosures. Prior studies document the presence of sensitive material in repositories~\cite{meli} and the work required to handle such incidents~\cite{krause}. The time an audit team has to respond depends on when a record reaches its pipeline. We model relevant records with binary marks on synthetic streams. The experiment starts with known arrival times and marks, so the ingestion delay can be evaluated independently of any content classifier.

A request budget creates competition between sources. Traditional refresh scheduling asks how frequently to revisit changing pages~\cite{wolf,cho,opt}. For a retained feed, an infrequent read can still recover every outstanding record. This makes records per request an ambiguous objective: it rewards large batches even when their contents are old. A finite page size adds a second constraint. If several pages are pending, a successful read may leave the data consumer far behind the source. When older records expire, the consumer can appear to catch up without processing them.

We ask four questions. \textbf{RQ1.} How much of an adaptive policy's yield advantage survives a comparison with a fixed schedule that uses the same waiting rule? \textbf{RQ2.} Do source-level gaps and event-level deadlines agree on the best schedule? \textbf{RQ3.} How sensitive are the results to budget, rejection semantics and the affected source? \textbf{RQ4.} What changes when a successful read returns only one page and records have finite lifetimes?

We contribute a finite-window accounting method that separates attempts, successful reads, timely records and losses. We derive a bound on the effect of consecutive rejections and a queue recurrence that explains how page limits can create persistent delay. We then compare matched policies in an event simulator and in a replay that executes cursor queries over a SQLite relation. The latter separates the effect of the source contract from the timing policy. We report event-time measurements throughout. We make no claims about database engine throughput.

\section{Related Work}
\paragraph{Stream progress and upstream visibility.}
Real-time stream processing requires predictable responses to changing input~\cite{stream}. The Dataflow model relates event time and processing time to correctness, latency and cost~\cite{dataflow}. Watermarks convey progress information across operators and help reason about completeness under out-of-order arrival~\cite{watermarks}. Our study concerns an earlier boundary. The reader has access to a source through a cursor, and records beyond a page limit remain outside the downstream system. Even for in-order arrivals, the last successful read time can advance while the cursor lags. We therefore retain the source trace as evaluation ground truth and measure what the reader actually obtains.

\paragraph{Which sources to visit.}
Early crawl policies order URLs by their expected utility~\cite{order}. Crawlers including Mercator~\cite{mercator} and UbiCrawler~\cite{ub} address the engineering of large-scale retrieval. Olston and Najork~\cite{survey} distinguish the challenges of discovering content and revisiting known pages. We fix the source set, remove link discovery and give every attempted read unit cost. This isolates a scheduling question that remains even with a small, stable set of feeds.

\paragraph{What changes between visits.}
Measurements of page evolution motivated incremental crawling~\cite{incremental,brewington}. Fetterly et al.~\cite{evolution} studied change across a large page collection, while Ntoulas et al.~\cite{ntoulas} examined the evolution of Web content from a search engine's perspective. Adar et al.~\cite{content} documented variation in how content changes over time. A short-lived item can disappear before a crawler visits again. Olston and Pandey~\cite{long} explicitly account for information longevity in recrawl scheduling. We compare a retained queue with an expiring queue on identical arrivals. This makes it possible to separate lateness caused by reading a backlog from loss caused by retention.

\paragraph{Refresh objectives.}
Work on distributing visits among changing pages~\cite{wolf,cho} raises the question of whose notion of freshness the scheduler optimizes. User-centric metrics attach value to what a searcher sees~\cite{freshness}. Azar et al.~\cite{near} derive tractable near-optimal policies for maintaining current copies. Kolobov et al.~\cite{opt} incorporate politeness constraints. These methods address a different loss than delayed delivery of every relevant event. Two updates followed by a single read can restore a current page copy while incurring two distinct event delays. We therefore derive a periodic reference for event delay and make no claim of outperforming page-freshness optimizers.

\paragraph{Information available to the scheduler.}
Estimating change rates from intermittent visits is a separate inference problem~\cite{estimate,rates}. Whittle's restless bandit formulation~\cite{whittle} captures the broader challenge of processes that continue to change while unobserved. Research on reinforcement learning for refresh~\cite{rl} and online cache synchronization~\cite{sync} studies how earlier scheduling decisions shape the feedback available to a learner. Zimmert et al.~\cite{noisy} use noisy external signals of change. Here counts become available only at a successful read. A static allocation informed by base rates helps distinguish the value of prior information from the effect of responding to new observations.

\paragraph{Age and service availability.}
Age of information tracks the time since generation of the freshest received update~\cite{age1,age}. The timing of deliberate waits~\cite{age2}, queue management~\cite{peak} and allocation among sources with stochastic arrivals~\cite{age4} can all affect age. Our successful-read clock also resets on a successful empty read. Such a read confirms there is no backlog while leaving the timestamp of the freshest item unchanged. HTTP status 429 can include a suggested waiting period.\footnote{RFC 6585, Section 4, \url{https://www.rfc-editor.org/rfc/rfc6585.html}.} The standard leaves the request-counting mechanism open. We test two rules to determine whether a ranking depends on this choice.

\paragraph{Time and the evaluation population.}
Time-based calibration~\cite{timebias} connects retrieval quality to time spent consuming results. In our setting the clock starts before a result is available. Work on tail latency~\cite{tail} motivates looking beyond a mean response time. However, reporting a tail percentile only for completed retrievals leaves out events for which a read never succeeded. We retain those events in the deadline denominator.

\section{Methodology}
\begin{figure*}[t]
\centering
\includegraphics[width=.96\textwidth]{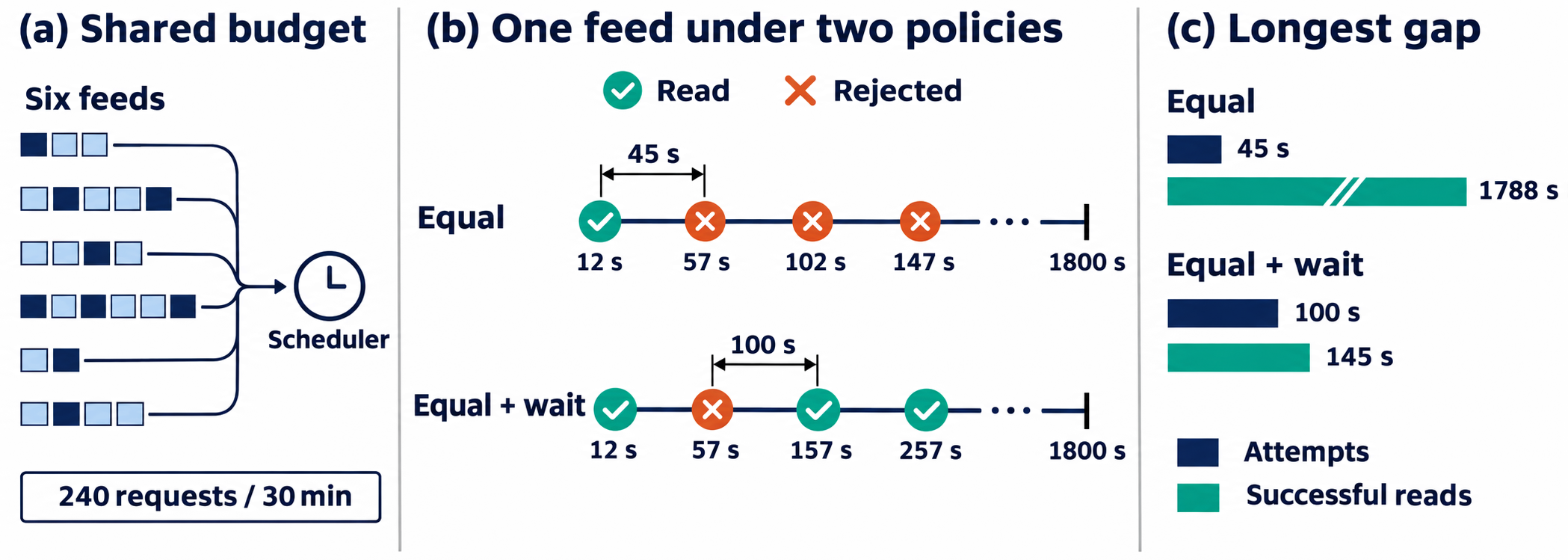}
\caption{Two clocks give opposite rankings. (a) Six simulated feeds share a cap of 240 attempts over 30 minutes. (b) On feed 6, each rejection restarts a 95-second quiet period. Equal repeats every 45 seconds. Equal + wait pauses for 100 seconds after rejection and succeeds at second 157. (c) Waiting raises the maximum attempt gap from 45 to 100 seconds but cuts the maximum successful-read gap from 1,788 to 145 seconds. Timelines and bars are schematic.}
\Description{Both policies read at second 12 and fail at second 57. Equal's subsequent attempts all fail through the end of the window. Equal plus wait resumes successful reads at seconds 157 and 257. The upper row has the shorter attempt gap and the longer successful-read gap.}
\label{fig:timeline}
\end{figure*}

We evaluate ingestion at both the source and record levels. For each source, we measure how long it goes without a successful read. For each relevant event, we measure whether it becomes available by a specified deadline. Figure~\ref{fig:timeline} illustrates why we record both attempts and successful reads before comparing policies.

\subsection{Event and request accounting}
An observation window spans $[0,H]$. Source $i$ emits events $e$ at times $a_e$, with relevance labels $z_e\in\{0,1\}$ and processing times $d_e$. A policy schedules at most $B$ attempts. Every attempt costs one unit, including a rejection. In the base model a successful read returns all previously unread records through the read time. We later limit the response size and lifetime of a record. Each event is counted once. Let $s_e$ be the time of the read that actually returns event $e$ within the window. Set $s_e=\infty$ if none occurs. We measure delay as
\begin{equation}
 L_e = \max(0.2,s_e-a_e)+d_e .
\end{equation}
The 0.2-second lower bound follows the original simulator. Processing can complete after $H$ for an event read by $H$. This convention affects the count of retrieved events near the boundary. The deadline analysis below excludes that boundary.

Let $M$ be the number of relevant arrivals, $D$ the number read by $H$, and $N$ the number of attempts. We report retrieval coverage $D/M$, yield $1000D/N$, and the interpolated 95th percentile of the finite $L_e$ among relevant events. We compute each quantity inside a run before averaging across runs. The mean of per-run percentiles describes a typical run's tail statistic. Pooling all events would instead give high-volume runs more weight.

\subsection{Two clocks for source coverage}\label{sec:clocks}
For a sequence $X$ of timestamps, append $0$ and $H$, sort the result, and denote its maximum adjacent difference by $g(X)$. Let $A_i$ and $S_i$ be attempt times and successful read times for source $i$. Define
\begin{equation}
 G_A=\max_i g(A_i), \qquad G_S=\max_i g(S_i).
\end{equation}
A source with no successful read has a gap of $H$. The last interval ends at the observation boundary even when another read is scheduled beyond it. Thus $G_S$ measures the largest observed gap within a run. It does not predict when the next read will occur.

\paragraph{A bound and a ranking reversal.}
Because $S_i\subseteq A_i$, removing failed attempts merges adjacent intervals. If at most $k$ consecutive attempts fail on any source, including at either boundary, each interval between consecutive successful reads or boundaries consists of at most $k+1$ attempt intervals. Hence
\begin{equation}
 G_A\le G_S\le \min\{H,(k+1)G_A\}.
\end{equation}
This argument also covers a source on which every attempt fails. Without information about the rejection streak, the tighter upper bound can be uninformative.

In the example in Figure~\ref{fig:timeline}, the observation window lasts $H=1800$ seconds. Let the first accepted read of one source occur at second 12. Suppose every later attempt less than 95 seconds after the preceding attempt is rejected. With a 45-second period the other 39 attempts on that source fail. The last successful read remains at second 12 and $G_S=1788$, while $G_A=45$ if all other sources follow the same period with small initial offsets. Now allow one failed request at second 57, then wait 100 seconds between attempts on this source. Its next success is at second 157. The largest attempt interval rises to 100 seconds while the largest successful-read gap falls to 145 seconds. The two clocks prefer opposite schedules under the same cap.

\subsection{A common denominator for deadline comparisons}
In a finite run, a relevant event still waiting at the endpoint has a right-censored delay. Incomplete observations are central to survival estimation~\cite{km}. Here the generator exposes every arrival, so we can avoid extrapolating beyond the observation period by specifying a cohort with complete follow-up for all deadlines.

For deadlines $w\in\{30,45,60,90\}$ seconds, form one eligible set $\mathcal E=\{e:z_e=1,\ a_e\le H-90\}$. Define
\begin{equation}
 R(w)=\frac{1}{|\mathcal E|}\sum_{e\in\mathcal E}\mathbf{1}\{L_e\le w\}.
\end{equation}
An unread event contributes zero at every deadline. The common cutoff ensures that any difference $R(v)-R(w)$ for $v>w$ counts the same cohort's additional completed events. Recomputing eligibility separately at each deadline would also change the mix of arrivals. The cost is the exclusion of the last 90 seconds, including events that could have met a shorter deadline. Full-window coverage remains visible through $D/M$.

\paragraph{A fluid approximation.}
For a stationary source with independent arrivals of uniformly distributed phase relative to a periodic read interval $h_i$, the residual wait is uniform on $[0,h_i]$. With constant processing delay $d$ and $w\ge d+0.2$, the probability of meeting the deadline is $\min\{1,(w-d)/h_i\}$. This explains why short deadlines reward concentrating effort on frequent sources. Once their deadlines are routinely met, extra visits yield little additional timely retrieval. We use this approximation for interpretation only. Transient bursts, initial offsets and rejected requests break its assumptions.

\subsection{Cursor progress and retained backlog}
\label{sec:pages}
For each source, let $c$ denote the sequence number of the last returned row, initially $-1$. A successful read at time $t$ selects the first $K$ rows with sequence number above $c$ and timestamp in $[t-T,t]$, in increasing sequence order. $T$ is the retention window. The cursor advances to the largest returned sequence number and remains unchanged on an empty page or rejection. A row that has expired cannot reappear, since read times are nondecreasing. Sequence numbers resolve ties between rounded timestamps. A page contains both relevant and irrelevant rows.

\paragraph{Backlog recurrence.}
Index successful reads of a single feed by $j$. Let $Q_j$ be the number of visible unread rows immediately after read $j$, $A_j$ the arrivals since its previous success, and $E_j$ the number of unread rows that expire in that interval, including any newly arrived rows already too old to read. With $Q_0=0$,
\begin{equation}
 Q_j=\max(0,Q_{j-1}+A_j-E_j-K).
\end{equation}
With full retention, induction gives $Q_j=\max_{0\le b\le j}\sum_{u=b+1}^{j}(A_u-K)$, including the empty sum. Thus any consecutive block of successes can leave backlog when arrivals in that block exceed its combined page capacity. The maximum time between successes does not determine this excess.

For example, ten arrivals per interval and eight rows per read add two outstanding rows at each success, even with perfectly regular reads. If a quiet interval follows, the queue may drain before the run ends. Full-window coverage can then hide the transient backlog. A smaller $T$ can reduce the same backlog by increasing $E_j$ instead of returning more rows.

\paragraph{Accounting invariants.}
At the end of the run each relevant row is either retrieved ($D$), unread and older than $T$ ($X$), or unread and still eligible ($P$). We verify $M=D+X+P$ with nonnegative terms. A row exactly at the age limit remains eligible. We label a successful read \emph{partial} when at least one visible unread row remains immediately after the page is returned. The partial-read fraction divides these reads by all successes, including empty reads. We use an auxiliary existence query for this diagnostic. It cannot affect the scheduler's feedback, and the query is excluded from the simulated request count.

\subsection{Scheduling policies and baselines}
\paragraph{Shared execution model.}
The simulator initializes six request clocks at seconds 2, 4, 6, 8, 10 and 12. It executes the earliest scheduled attempt, breaking ties by increasing source index. Only that source's next timestamp changes. Reads are instantaneous in simulation time and processing delay does not block another read. Execution stops at the cap or when the next attempt would exceed $H$. All schedules see the same stream within a paired run.

\paragraph{Equal and Equal + wait.}
Equal uses period $6H/B$ on all sources. It provides a diagnostic baseline that ignores rejection. Equal + wait follows the same period until rejection, then uses a minimum interval of 100 seconds on the affected source for the rest of the run. It leaves the unused requests unspent. Adaptive and Rate prior use this same 100-second rule. A comparison against Equal + wait therefore controls for the explicit waiting rule, although the policies may experience different numbers of rejections. Equal is a simulator control only.

\paragraph{Rate prior.}
A static reference uses the generator's base update rates $\lambda_i$ and relevance probabilities $p_i$ before any burst. Write $q_i=\lambda_i p_i$. For stationary independent arrivals with periodic reads at frequency $f_i$, the mean residual wait is $1/(2f_i)$. Ignoring boundaries and rejection, minimizing the rate-weighted sum $\sum_i q_i/(2f_i)$ subject to $\sum_i f_i=B/H$ gives $f_i\propto\sqrt{q_i}$ by differentiation. We apply this allocation once, subject to minimum intervals and the shared waiting rule. We give it accurate base rates to test how much a strong prior can explain. It has no knowledge of future events or burst times and is not an upper bound on deadline recall.

\subsection{Adaptive allocation}
The adaptive policy observes the number of new updates $n_i$ and relevant updates $m_i$ on each read. A rejection gives both counts zero. At each attempt on $i$, the policy updates two exponential moving averages,
\begin{align}
 u_i &\gets 0.65u_i+0.35\min(1,n_i/6),\\
 y_i &\gets 0.65y_i+0.35\min(1,m_i/1.5).
\end{align}
The counts summarize the contents of a read. They depend on how long the source has accumulated updates. In particular, two sources with the same arrival rate can produce different feedback because their intervals differ.

The rejection penalty $b_i$ starts at zero, increases by 0.60 up to one on rejection and decays by a factor of 0.60 on success. With $t$ the current time, $\ell_j$ the last successful read time (initially zero), and $h_j$ a reference interval, let $a_j=\min(1.1,(t-\ell_j)/h_j)$. Compute for all sources
\begin{align}
 v_j &= 0.38u_j+0.34y_j+0.28a_j-0.45b_j,\\
 w_j &= \frac{\sqrt{\operatorname{clip}(v_j,0.05,1.50)}}{1+2.4b_j}.
\end{align}
The implementation rounds the clipped score to four decimal places before taking its square root. The reference rate is $c_j=3600/h_j$ per hour. With $C=3600B/H$ the nominal hourly capacity, $C>\sum_j c_j$ in every experiment. The allocation is
\begin{equation}
 x_i=c_i+\left(C-\sum_j c_j\right)
 \left(\frac{\rho}{6}+(1-\rho)\frac{w_i}{\sum_j w_j}\right),
 \quad \rho=0.35 .
\end{equation}
The policy uses the ceiling of $3600/x_i$ seconds, subject to the source minimum in Table~\ref{tab:streams} and the shared wait after a rejection. It recomputes weights after updating the current source, so the current age is zero after a success. Other sources keep their previously scheduled times. The common attempt counter enforces the cap. Reference intervals do not guarantee a bound on successful-read gaps.

\begin{table}[t]
\caption{Synthetic sources. Rates are updates per minute. The last two columns are interval parameters in seconds.}
\label{tab:streams}
\centering
\begin{tabular}{crrrr}
\toprule
Source & Rate $\lambda_i$ & Mark $p_i$ & Minimum & Reference $h_i$ \\
\midrule
1 & 3.20 & 0.34 & 10 & 300\\
2 & 1.80 & 0.30 & 15 & 360\\
3 & 2.10 & 0.25 & 12 & 300\\
4 & 0.90 & 0.20 & 25 & 450\\
5 & 0.25 & 0.08 & 40 & 600\\
6 & 0.30 & 0.12 & 30 & 600\\
\bottomrule
\end{tabular}
\end{table}

\paragraph{Initialization and ablations.}
Adaptive uses coarse prior information. It initializes $u_i$ to 0.55 if $\lambda_i\ge1.5$ and 0.18 otherwise, and $y_i$ to 0.40 if $p_i\ge0.25$ and 0.12 otherwise. We compare four single changes. \emph{Cold} uses $(0.25,0.15)$ for every source. \emph{No yield} removes $0.34y_j$ from the score. \emph{No age} removes $0.28a_j$. \emph{No uniform share} sets $\rho=0$ but retains the reference allocation. Coefficients of the other terms stay unchanged. The weights and constants are inherited heuristic settings. We do not infer their optimality from the evaluation.

\section{Experiments}
\subsection{Experimental setup}
\paragraph{Streams.}
Each synthetic trace lasts $H=1800$ seconds. The generator draws exponential interarrival times per source and assigns independent Bernoulli relevance marks conditional on source and time. Processing time is uniform from 0.9 to 2.8 seconds. The generator rounds event timestamps and processing times to hundredths of a second and consumes a further independent draw for notification delay, excluded from $L_e$. These numerical choices reproduce the original traces. There is no network connection, credential material, user data or live collection in the evaluation.

\paragraph{Workloads.}
Steady uses Table~\ref{tab:streams} throughout. Burst multiplies the arrival rate of source 1 by 4.2 and its marking probability by 1.35 during the interval from $0.18H$ to $0.58H$. The rate for an interarrival draw uses the time at the beginning of the draw, while the mark uses the resulting arrival time. Hence the simulation approximates a rate change at the boundary. Burst + rejection reuses precisely the Burst arrivals and marks but applies a rejection process to source 6. Source 6 has a low relevant arrival rate, so a gap there can affect few events. We separately move the same process to source 1.

\paragraph{Rejection models.}
Under the original renewal rule, an attempt less than 95 seconds after the preceding attempt on the affected source fails. Each rejection also sets a 75-second cooldown. Since every failure resets both timers, the 95-second requirement dominates. In a second model, the 95 seconds run from the last successful read. A rejection outside an active cooldown starts a 75-second cooldown, and attempts during that cooldown do not extend it. These are alternative synthetic service behaviors. Neither represents a measured service contract. All policies face the same model within each comparison.

\paragraph{Reproduction and additional runs.}
Reproducibility studies in IR have examined how conclusions transfer when evaluation involves simulated users~\cite{repeat}. In our simulation, the corresponding checks are whether a second implementation recovers archived metrics and whether the comparisons persist on new draws. We first reimplemented the simulation as a stand-alone event replay and compared Equal and Adaptive with 150 archived paired records at $B=240$. These cover seeds 1--50 in each workload. The replay matched all recorded counts, yields, latency percentiles, maximum attempt gaps and rejection counts at the stored precision. Successful-read gaps and deadline recall required new instrumentation. We also evaluated the other six policy variants on these traces.

We then generated seeds 51--100 using the same model and evaluated all eight variants at $B\in\{120,240,360\}$. The main grid contains $50\times3\times8+50\times3\times3\times8=4800$ policy runs. A sensitivity grid of $50\times2\times2\times4=800$ evaluations crosses the two rejection models and two affected sources for the four main policies at $B=240$ on burst traces. It repeats one condition of the main grid. Runs that share traces do not constitute independent samples.

\paragraph{Aggregation.}
IR evaluations are sensitive to the choice of statistical procedure~\cite{sigtest,urbano}. We report paired effect sizes and intervals, treating the seed as the sampling unit. Except where stated, results use the additional seeds and $B=240$. We first average the three workload-specific policy differences for each seed with equal weight. For each contrast we resample the 50 seed averages with replacement 10,000 times and report the 2.5th and 97.5th percentiles of the resampled mean~\cite{bootstrap}. Each draw keeps all workloads and both policies together. This preserves the pairing between burst traces with and without rejection. Intervals are pointwise, describe Monte Carlo variability under the generator and do not account for model uncertainty or the choice of metrics. The analysis is exploratory.

\begin{table*}[t]
\caption{Mean outcomes on seeds 51--100 at a cap of 240 attempts. Each workload has equal weight. Yield is retrieved relevant events per 1,000 attempts. $Q_{95}$ uses retrieved events only. Both gaps and $Q_{95}$ are in seconds. The simulator rounds each $G_A$ to tenths before averaging, explaining the 0.02 s rounding difference for Rate prior. The same eligible arrivals enter all deadline columns.}
\label{tab:main}
\centering
\begin{tabular}{lrrrrrrrrrr}
\toprule
Policy & Attempts & Retrieved & Yield & Coverage (\%) & $Q_{95}$ & $G_A$ & $G_S$ & $R(30)$ (\%) & $R(45)$ (\%) & $R(60)$ (\%)\\
\midrule
Equal & 240.00 & 109.33 & 455.53 & 98.29 & 44.09 & 45.00 & 626.00 & 62.91 & 95.80 & 99.79\\
Equal + wait & 233.00 & 109.60 & 473.91 & 98.51 & 44.14 & 63.33 & 78.33 & 62.99 & 95.92 & 99.94\\
Adaptive & 230.63 & 110.31 & 479.66 & 99.19 & 40.00 & 77.05 & 96.05 & 79.75 & 97.46 & 99.84\\
Rate prior & 240.00 & 109.87 & 457.78 & 98.81 & 33.22 & 172.80 & 172.78 & 91.43 & 97.81 & 99.16\\
\bottomrule
\end{tabular}
\end{table*}

\subsection{RQ1: Yield under matched waiting rules}
On the archived seeds, Adaptive improved mean yield from 457.86 to 482.64 relative to Equal, a 5.41\% increase. The number retrieved rose from 109.89 to 110.96 per run, an increase of 0.98\%. Across the 150 pairs, Adaptive retrieved more relevant events in 92, the same number in 57 and fewer in one. Yield increased in every pair. The difference between these two summaries reflects the reduced number of attempts, from 240 to 230.57 on average.

The additional seeds show a similar pattern (Table~\ref{tab:main}). The relative yield difference is 5.30\% against Equal and 1.21\% against Equal + wait. With the latter control, the paired mean gain is 5.75 relevant events per 1,000 attempts (95\% interval 5.01 to 6.52). Mean delay at the 95th percentile falls by 4.13 seconds (3.68 to 4.59). These are comparisons at the same upper bound. They do not enforce equal realized expenditure.

\paragraph{A reversal in the workload with rejection.}
Under Burst + rejection, Equal spends 39 attempts on failed reads. Equal + wait and Adaptive each spend one. Equal + wait retrieves 129.50 events in 219 attempts on average, whereas Adaptive retrieves 130.16 in 224 attempts. Consequently, Equal + wait has higher yield, 591.32 versus 581.01. Adaptive retains a shorter mean $Q_{95}$, 39.17 versus 44.32 seconds. On the Steady and Burst workloads, where the explicit waiting rule never activates, Adaptive's yields are 301.95 and 556.03, compared with 290.83 and 539.58 for either equal schedule. Averaging across workloads hides the reversal.

\begin{figure}[t]
\centering
\includegraphics[width=\columnwidth]{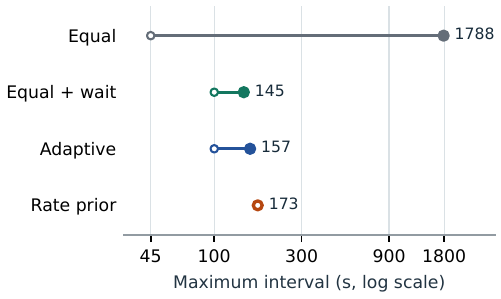}
\caption{Burst + rejection at $B=240$. Open circles mark maximum attempt gaps and filled circles mark maximum successful-read gaps. Labels give successful-read gaps in seconds. For Rate prior the markers coincide.}
\Description{Equal makes attempts every 45 seconds but leaves a 1788-second successful-read gap. The other policies have successful-read gaps between 145 and 173 seconds.}
\label{fig:gaps}
\end{figure}

\subsection{RQ2: Retrieval speed and source coverage}
In the rejection workload, Equal has the shortest attempt gap and the longest successful-read gap (Figure~\ref{fig:gaps}). The construction in Section~\ref{sec:clocks} explains the entire 1,788-second gap. The missing source accounts for relatively few marks, so the conditional $Q_{95}$ for Equal is 44.18 seconds, the same to two decimals as on Burst without rejection. Even coverage remains as high as 98.26\%. A near-complete event count is compatible with the loss of effective service on one feed.

Across workloads, Adaptive reduces the mean longest successful-read gap relative to Equal by almost nine minutes. Comparing against Equal + wait instead changes the sign. Adaptive increases that gap by 17.71 seconds (17.51 to 17.91). Relative to Rate prior, Adaptive reduces the longest successful-read gap by 76.73 seconds (76.54 to 76.93) but increases $Q_{95}$ by 6.78 seconds (6.04 to 7.49). The static reference allocates very long intervals to the two low-rate sources. It serves the typical relevant arrival quickly at the cost of sparse observation elsewhere.

\begin{figure*}[t]
\centering
\includegraphics[width=\textwidth]{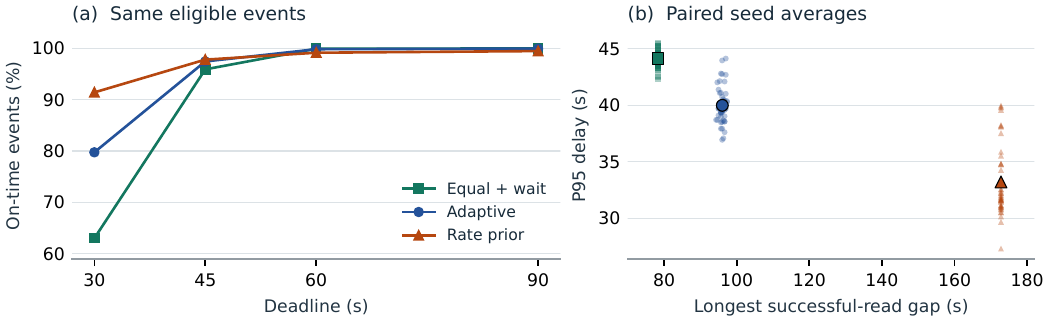}
\caption{Deadline recall and source coverage at 240 attempts. Panel (a) joins four measured deadlines for the same cohort. Panel (b) shows the three-workload mean for each seed. Outlined points denote averages across seeds. The Rate prior policy has the lowest conditional delay and the largest successful-read gap among these three policies.}
\Description{At 30 seconds Rate prior leads Adaptive, which leads Equal plus wait. At 60 seconds the order reverses. The delay versus gap scatter shows three separated groups of seed averages.}
\label{fig:tradeoff}
\end{figure*}

\paragraph{Deadline dependence.}
At 30 seconds, Adaptive gains 16.75 percentage points over Equal + wait (15.82 to 17.69). At 45 seconds the gain is 1.54 points (1.11 to 1.96). At 60 seconds it trails by 0.10 points (0.05 to 0.16). The latter difference is small in practical terms. The large early gain and near tie at 60 seconds describe when events become available. Equal + wait retrieves an additional 36.95 percentage points of the cohort between seconds 30 and 60, compared with 20.09 for Adaptive. The static reference leads Adaptive by 11.68 points at 30 seconds but trails by 0.68 points at 60 seconds. Figure~\ref{fig:tradeoff} shows that deadline selection can change the preferred schedule even when the event set is held fixed.

\begin{table}[t]
\caption{Sensitivity to the request cap on additional seeds. Entries are workload means. $G_S$ is in seconds.}
\label{tab:budget}
\centering
\begin{tabular}{rlrrr}
\toprule
$B$ & Policy & $R(30)$ (\%) & $R(60)$ (\%) & $G_S$\\
\midrule
120 & Equal + wait & 32.14 & 65.30 & 123.33\\
    & Adaptive & 37.94 & 79.68 & 140.75\\
    & Rate prior & 51.04 & 92.04 & 345.55\\
\midrule
360 & Equal + wait & 93.70 & 99.90 & 63.33\\
    & Adaptive & 95.59 & 99.94 & 74.00\\
    & Rate prior & 97.37 & 99.29 & 138.74\\
\bottomrule
\end{tabular}
\end{table}

\subsection{RQ3: Sensitivity to workload and budget}
\paragraph{Budget.}
At 120 attempts the 60-second deadline remains demanding. Adaptive gains 14.38 percentage points over Equal + wait and trails Rate prior by 12.36 points (Table~\ref{tab:budget}). At 360 attempts every policy in the table exceeds 99\% at 60 seconds. Even then the successful-read gap for Rate prior is more than twice that of Equal + wait. For the same deadline, the observed ranking at 240 attempts therefore cannot be extrapolated to the smaller budget.

\paragraph{Rejection behavior.}
Table~\ref{tab:law} separates two mechanisms. First, under renewal, repeated failed attempts prevent Equal from reading the affected source again. Under the alternative rule, the attempt at 45 seconds after success triggers a cooldown, the attempt at 90 seconds cannot extend it, and the attempt at 135 seconds succeeds. This changes $G_S$ from 1,788 to 135 seconds for source 6. The controlled policy still waits 100 seconds after its first rejection and exhibits a gap of 145 seconds. Its advantage over Equal in successful-read gaps depends on whether rejections extend the quiet period.

Second, moving the same renewal process from source 6 to the burst source reduces Equal's coverage from 98.26\% to 28.90\%. Its longest successful-read gap changes by just ten seconds, the difference between the initial offsets. Thus a coverage figure alone can substantially understate interruption on a low-volume source, while a worst-case gap alone does not quantify how many relevant events are affected. 

\begin{table}[t]
\caption{Burst traces, $B=240$. Each cell shows coverage in percent and maximum successful-read gap in seconds, averaged across seeds. Renewal extends the quiet period after failures.}
\label{tab:law}
\centering
\begin{tabular}{llrr}
\toprule
Source & Renewal & Equal & Equal + wait\\
\midrule
6 (quiet) & Yes & 98.26 / 1788 & 98.90 / 145\\
6 (quiet) & No  & 98.90 / 135 & 98.90 / 145\\
1 (burst) & Yes & 28.90 / 1798 & 98.74 / 145\\
1 (burst) & No  & 98.90 / 135 & 98.74 / 145\\
\bottomrule
\end{tabular}
\end{table}

\subsection{Ablation study}
Table~\ref{tab:ablation} reports one change at a time. Removing the uniform share increases $R(30)$ by 2.50 points and lengthens $G_S$ by 28.36 seconds. It also reduces $R(60)$ by 0.51 points. In this setting the uniform component trades early retrieval for more frequent observation of the least visited sources. Removing yield feedback lowers $R(30)$ to 75.08\% despite an increase in yield per request. The two quantities share the same relevance labels but reward different behavior.

Removing the age term slightly improves both $R(30)$ and the mean longest successful-read gap at this cap. The term enters an asynchronous calculation. When the current source succeeds, its own age is zero and the ages of other sources influence only the denominator of its allocation. Recomputing those scores does not move an already scheduled read forward. This scheduling detail limits what can be inferred from the presence of an age variable in the priority formula. Cold initialization changes $R(30)$ by less than one point. These isolated changes do not establish the effect of jointly retuning the policy.

\begin{table}[t]
\caption{Single-component changes at $B=240$. The reference allocation remains active in every row.}
\label{tab:ablation}
\centering
\begin{tabular}{lrrrr}
\toprule
Variant & Yield & $R(30)$ (\%) & $R(60)$ (\%) & $G_S$ (s)\\
\midrule
Adaptive & 479.66 & 79.75 & 99.84 & 96.05\\
Cold & 479.95 & 78.92 & 99.86 & 93.01\\
No yield & 484.35 & 75.08 & 99.92 & 91.23\\
No age & 470.14 & 80.65 & 99.83 & 95.21\\
No uniform share & 484.33 & 82.25 & 99.33 & 124.41\\
\bottomrule
\end{tabular}
\end{table}

\subsection{RQ4: Page limits and expiration}
We now replace the full-drain reader with the cursor semantics of Section~\ref{sec:pages}. This comparison uses Burst + rejection, the renewal rule on feed 6, seeds 51--100 and $B=240$. We materialize each trace in SQLite 3.49.1 in memory, keyed by source and sequence number. At each successful attempt the reader executes a query equivalent to:
\begin{verbatim}
SELECT seq, ts, mark, delay FROM events
WHERE src = :source AND seq > :cursor
  AND ts >= :now - :retention AND ts <= :now
ORDER BY seq LIMIT :page_size
\end{verbatim}
The time predicate implements logical expiration. Adaptive receives feedback only from the rows returned, so its future schedule can change with the page size. SQL execution time is excluded from simulated event delay.

We cross four base policies with five page sizes (2, 4, 8, 16 and unrestricted) and three retention windows (60, 120 and 1,800 seconds). The last window spans the full run. This yields $4\times5\times3\times50=3000$ replays. For all 200 unrestricted full-retention controls the SQL reader matches every base metric from the array reader. We check uniqueness of returned rows, eligibility at read time and the final accounting of relevant events. Intervals here use paired seed differences within this workload.

\begin{figure*}[t]
\centering
\includegraphics[width=\textwidth]{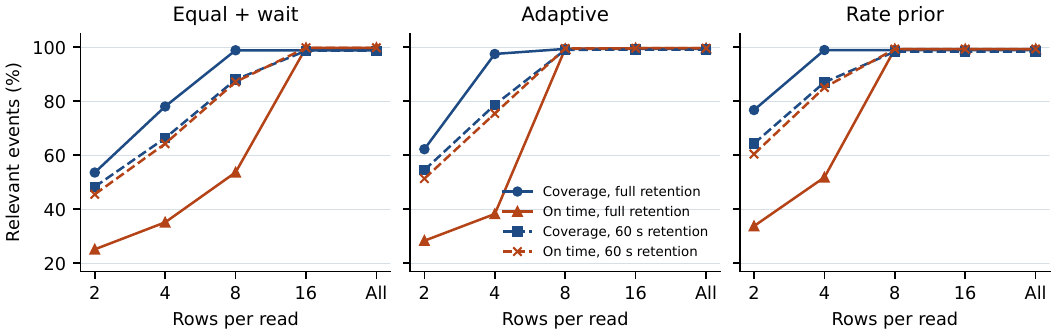}
\caption{Page capacity under Burst + rejection. Blue curves give full-window coverage and orange curves give 60-second recall on the common cohort. Each point averages 50 seeds. Dashed curves use 60-second retention. The two metrics have different eligible populations, so one can exceed the other.}
\Description{For Equal plus wait, coverage recovers at eight rows while on-time recall remains near 54 percent. At four rows, expiration increases on-time recall but reduces full-window coverage for each policy shown.}
\label{fig:pages}
\end{figure*}

\paragraph{A hidden backlog at unchanged coverage.}
For Equal + wait, limiting each read to eight rows leaves coverage unchanged in every pair of runs. Yet 60-second recall drops from 99.83\% to 53.68\%, a loss of 46.15 percentage points (95\% interval 43.07 to 49.10). The mean per-run $Q_{95}$ grows from 44.32 to 194.64 seconds. The mean share of successful reads leaving a backlog reaches 9.18\%. The schedule and the maximum successful-read gap of 145 seconds remain unchanged. The difference arises entirely inside successful reads.

During the burst, feed 1 generates approximately $3.2\times4.2\times45/60=10.08$ rows per nominal 45-second interval. This exceeds an eight-row page. Outside the burst the corresponding expectation is only 2.4. Excess rows can accumulate and then drain before the run ends. This calculation is a local stationary approximation because some interarrival draws cross the burst boundary. Figure~\ref{fig:pages} shows that increasing the page size to 16 restores mean $R(60)$ to 99.83\% for Equal + wait.

\begin{table*}[t]
\caption{Four rows per read under Burst + rejection. $T$ is retention in seconds. Full spans the run. $X$ and $P$ count expired and still pending relevant rows at the endpoint. Partial is the percentage of successful reads leaving visible backlog. Each row averages 50 runs.}
\label{tab:retention}
\centering
\begin{tabular}{llrrrrrr}
\toprule
Policy & $T$ & Coverage (\%) & $R(60)$ (\%) & $Q_{95}$ (s) & Partial (\%) & $X$ & $P$\\
\midrule
Equal + wait & Full & 78.08 & 35.18 & 786.81 & 15.46 & 0.00 & 28.86\\
Equal + wait & 120 & 67.59 & 42.43 & 118.20 & 10.54 & 41.00 & 1.54\\
Equal + wait & 60 & 66.38 & 64.30 & 58.68 & 9.38 & 42.64 & 1.52\\
\midrule
Adaptive & Full & 97.54 & 38.27 & 461.30 & 21.36 & 0.00 & 3.34\\
Adaptive & 120 & 81.21 & 45.57 & 118.56 & 13.57 & 23.76 & 1.00\\
Adaptive & 60 & 78.69 & 75.46 & 58.98 & 12.18 & 27.30 & 0.72\\
\midrule
Rate prior & Full & 98.98 & 51.83 & 217.83 & 18.03 & 0.00 & 1.34\\
Rate prior & 120 & 91.18 & 54.29 & 115.07 & 14.72 & 10.42 & 1.34\\
Rate prior & 60 & 87.02 & 85.10 & 58.46 & 13.12 & 15.98 & 1.24\\
\bottomrule
\end{tabular}
\end{table*}

\paragraph{Expiration improves a deadline metric while losing records.}
At four rows per read, shortening retention from the full run to 60 seconds reduces Adaptive's coverage by 18.84 points (17.72 to 19.96) while raising $R(60)$ by 37.19 points (35.85 to 38.56). Expired records in the common cohort count as misses. Under oldest-first service, discarding old rows frees slots for later arrivals. The lower conditional delay also reflects the removal of old rows from its sample.

Table~\ref{tab:retention} separates these effects. With full retention Adaptive ends with 3.34 pending relevant records on average. At 60 seconds only 0.72 are pending, but 27.30 have expired unread. Equal + wait exhibits the same qualitative reversal even though its request times do not change. Adaptive feedback is therefore unnecessary for the reversal. Expiration would be unacceptable for an audit requiring every record.

\paragraph{When the preferred schedule changes.}
Under full retention and unrestricted reads, Equal + wait slightly exceeds Adaptive on $R(60)$ in this workload (99.83\% versus 99.66\%). At eight rows it trails Adaptive by 45.75 points (53.68\% versus 99.43\%). At four rows even Rate prior delivers only 51.83\% on time despite 98.98\% coverage. Assuming every read drains the source can conceal the capacity regime that determines which policy to select.

\subsection{Discussion and limitations}
\paragraph{What can be attributed to adaptation?}
Sharing the waiting rule removes most of the yield difference. The remaining 1.21\% still reflects different timestamps and realized expenditures. A control that redistributes unused requests during cooldown would test an alternative setting in which the budget must be exhausted.

\paragraph{Selecting an evaluation target.}
For an application with a 30-second deadline, the difference between 62.99\% and 79.75\% matters despite near parity at 60 seconds. For a service obligation on every source, report the fraction of runs violating the gap limit. A mean of maxima cannot certify compliance.

\paragraph{External validity.}
Six synthetic queues, fixed initial offsets and a single burst shape cannot establish performance on heterogeneous Web services. The affected source stays fixed within each run. Renewal creates a severe failure mode, and the shared 100-second wait exceeds the 95-second quiet period. Actual limits may vary with other traffic. Our results cannot establish operational rates for external services.

The SQL extension models an ordered cursor with a row limit and a time filter. It excludes variable row sizes, out-of-order commits, concurrent writers and storage contention. Both readers assume perfect labels, immediate feedback, constant cost per attempt and no duplicate updates. A classifier with false positives could direct future reads toward noisy sources. In addition, the static comparator knows base rates that a deployed service would have to estimate. These assumptions limit the interpretation of both the absolute figures and the relative ranking. Offline evaluation of recommendation policies~\cite{yahoo} and ranking with biased feedback~\cite{unbiased} both highlight the importance of how observations entered a log. An independent evaluation on authorized, de-identified event logs would need arrival times for items missed by the evaluated policies. Logs containing only the items one policy retrieved cannot provide that denominator.

\paragraph{Reproducibility and ethics.}
The offline replay uses numeric source indices, timestamps and binary relevance marks. The reference version of the artifact is commit 65fd5dd. It does not contact any monitored site, acquire credentials or evaluate the validity of a credential. The package includes input traces, policy implementations, a SQLite reader, paired summaries and plotting scripts. Only the regression checks use archived rows. All new measurements come from synthetic replay.

\section{Conclusion}
A system can make frequent attempts without reading a source, and it can read a source regularly without keeping up with its records. Matching the waiting rule reduced the apparent yield advantage of adaptive allocation from 5.30\% to 1.21\%. In the SQL replay, eight-row pages left coverage unchanged for Equal + wait but reduced 60-second recall by 46.15 percentage points. Expiration could reverse part of that decline by sacrificing records. We recommend reporting the source contract, the attempt and success clocks, and an accounting of retrieved, pending and expired records together. The empirical magnitudes apply to the simulated workloads and require evaluation on independent ingestion traces.

\paragraph{Disclosure of generative AI use.}
OpenAI Codex was used to develop the evaluation design, implement and run the offline replay and analysis, prepare figures, organize references, and draft and revise the manuscript. OpenAI image generation produced the schematic in Figure~\ref{fig:timeline}. Numerical results were calculated by the simulation and analysis scripts.

\bibliographystyle{ACM-Reference-Format}
\bibliography{refs}
\end{document}